\documentclass[
twocolumn,
amsmath,
amssymb,
amsfonts,
aps
]{revtex4-2}

\usepackage{graphicx}
\usepackage{dcolumn}
\usepackage{bm}
\usepackage[colorlinks=true, citecolor=blue, linkcolor=blue, urlcolor=blue]{hyperref}
\usepackage{braket}
\usepackage{comment}
\usepackage{amsthm}

\theoremstyle{definition}
\newtheorem{examplex}{Example}
\newenvironment{example}
  {\pushQED{\qed}\examplex}
  {\popQED\endexamplex}

\usepackage{tikz}
\usetikzlibrary{quantikz2}
\usepackage{booktabs}
\usepackage{multirow}
\usepackage{orcidlink}

\usepackage{enumitem}

\usepackage[normalem]{ulem}

\begin{document}

\title{Beyond prepare-and-measure: Echo-mediated estimation of observable moments with fewer shots and suppressed noise-induced bias}

\author{Sergey N. Filippov}
\affiliation{Algorithmiq S.r.l., Via della Chiusa 15, 20123 Milan, Italy}
\author{Tommaso Tufarelli}
\affiliation{Algorithmiq S.r.l., Via della Chiusa 15, 20123 Milan, Italy}
\author{Stefan Knecht}
\affiliation{Algorithmiq S.r.l., Via della Chiusa 15, 20123 Milan, Italy}
\author{Guillermo Garc\'{\i}a-P\'{e}rez}
\affiliation{Algorithmiq S.r.l., Via della Chiusa 15, 20123 Milan, Italy}

\begin{abstract}
Extracting reliable observable estimates from quantum computers is central to using these devices productively for studying complex many-body and molecular systems. Even the seemingly optimal direct-measurement estimation (DME), i.e., measuring the prepared state in the \emph{eigenbasis} of the observable, is fundamentally limited in two ways: shot noise sets a floor on statistical precision (standard quantum limit), and residual hardware errors introduce a systematic estimation bias. Here we introduce \emph{echo-mediated estimation} (EME), which infers certain functions $\theta(\langle A\rangle, \langle A^2\rangle, \ldots)$ of observable moments indirectly through the Loschmidt-echo return probability under a time-local perturbation $\exp(-i\delta A)$, rather than by measuring them directly. We provide theoretical guarantees that EME reduces the statistical error by 12--50\% relative to the standard quantum limit in analytically tractable models, which is equivalent to a 1.3--4x shot reduction in attaining the same accuracy as DME. We support this finding numerically by considering magnetization fluctuations in the spin-liquid phase of the Kitaev material. Being equipped with a natural calibration point at $\delta = 0$, EME also suppresses the dominant part of the noise-induced systematic bias without requiring any noise characterization. We demonstrate this effect in a spin-discrimination problem for the ground state of the oxygen-evolving complex, where DME is misled by the noise-induced bias but EME is not. EME thus offers a noise-agnostic route to more accurate estimation of observable moments on both near-term and fault-tolerant quantum computers prone to residual logical errors and limited by the measurement-shot budget.
\end{abstract}

\maketitle

\section{\label{section-introduction} Introduction}

Quantum echo, whether defined for states or for operators, has proven to be a valuable diagnostic tool across quantum many-body physics. The Loschmidt echo for states~\cite{gorin2006,prosen2003} has long served to probe the sensitivity of dynamics to perturbations, quantum chaos, and decoherence~\cite{jalabert2001,goussev2012,sanchez2022,karch2025}, with its thermodynamic aspects explored via quantum information scrambling~\cite{campisi2017}. The ensemble average over Loschmidt echoes for states~\cite{yan2020} and the operator Loschmidt echo~\cite{sahu2022,sreeram2025,filippov2025ole,barron2026observable} are related to the out-of-time-order correlation function~\cite{larkin1969,swingle2018}, which captures how information spreads across the degrees of freedom of a many-body system and is connected to thermalization, operator hydrodynamics, and the butterfly effect~\cite{shenker2014,roberts2015localized,roberts2015diagnosing,maldacena2016,garciamata2023,white2023operatorgrowth,zhou2026,yan2020sinitsyn,harris2022}. The measurement of quantum echoes on quantum hardware has become a benchmark for probing many-body dynamics and molecular geometry~\cite{landsman2019,mi2021,gao2025signal,zhang2025molecular}, as well as for challenging the limits of classical simulation~\cite{googlequantum2025otoc,barron2026observable}.

Beyond these diagnostic uses, the same sensitivity to perturbations that makes the echo a probe of quantum dynamics also makes it a resource for quantum metrology and interferometry: the echo signal is directly related to the quantum Fisher information of the probe state with respect to the perturbation $V_{\delta}$, and variational protocols that extract the echo experimentally have been used to guide state preparation $\ket{\psi}=U\ket{\boldsymbol{0}}$ so as to achieve metrological enhancement in the estimation of the parameter $\delta$~\cite{macri2016,liu2025variational}. In contrast to the metrological setting of phase estimation, we work in the complementary scenario where the $\delta$-parameter is known, and we are instead interested in detecting specific properties of the prepared state $U\ket{\boldsymbol{0}}$. In our framework, execution of the echo-type circuit $U^{\dag} V_\delta U$ with $V_{\delta} = e^{-i \delta A}$, followed by the binary projective measurement $\{\ket{\boldsymbol{0}}\!\bra{\boldsymbol{0}},\mathbb I-\ket{\boldsymbol{0}}\!\bra{\boldsymbol{0}}\}$, enables the estimation of some functions $\theta (\braket{A},\braket{A^2},\ldots)$, where $\braket{\bullet}=\bra{\boldsymbol{0}}U^\dagger \bullet U\ket{\boldsymbol{0}}$. We refer to indirect estimations of state properties through the Loschmidt-echo circuits as \emph{echo-mediated estimation} (EME).

\begin{figure}
\includegraphics[width=1.0\columnwidth]{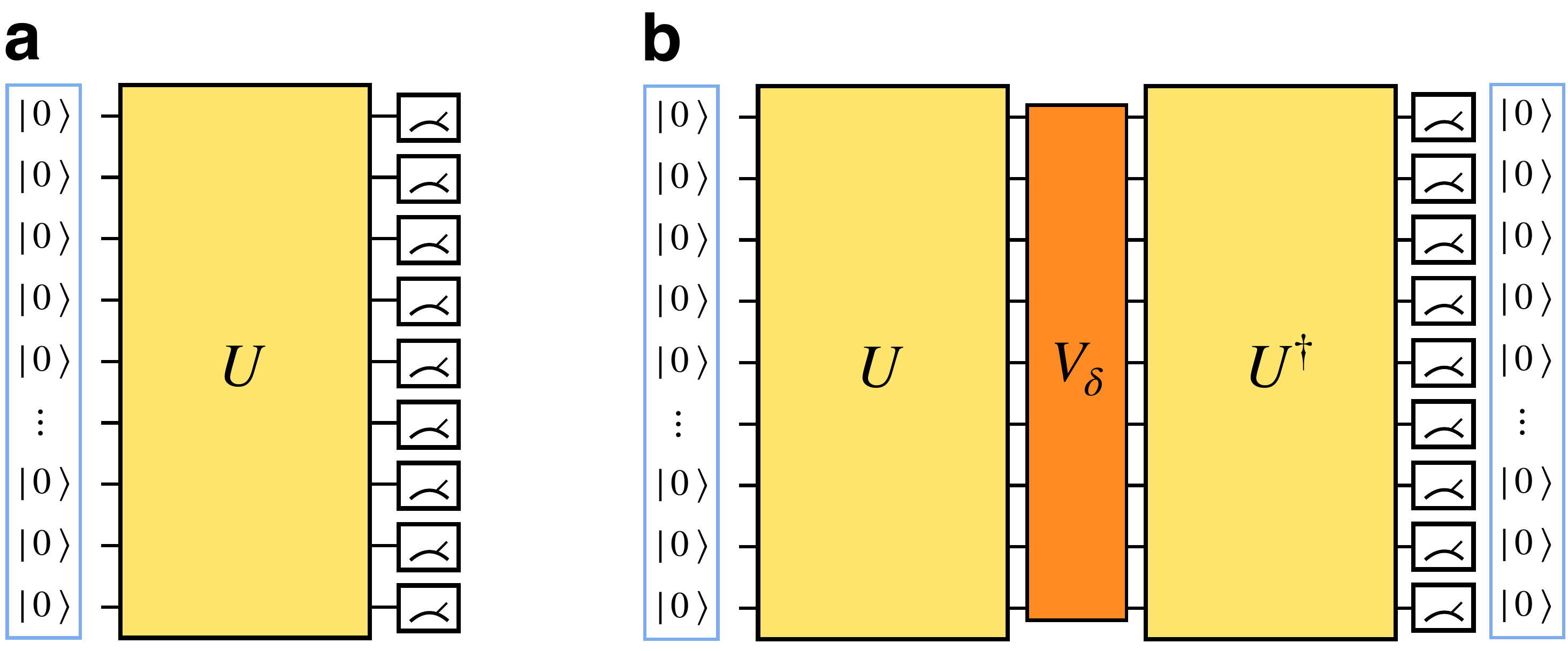}
\caption{\label{figure1} \textbf{Direct-measurement estimation (DME) and echo-mediated estimation (EME).} (a)~Prepare-and-measure procedure for DME of functions $\theta (\braket{A},\braket{A^2},\ldots)$, where $A$ is diagonal in the computational basis. (b)~EME relates the Loschmidt-echo signal $p_{\delta} = |\braket{V_{\delta}}|^2$ to $\theta (\braket{A},\braket{A^2},\ldots)$ through the perturbation $V_{\delta} = \exp(-i \delta A)$ of variable strength $\delta$ that does not need to be small.}
\end{figure}

We show two main advantages of EME as compared to direct-measurement estimation (DME) in the prepare-and-measure scenario, even if the latter allows measurements in the eigenbasis of $A$ [cf. Figs.~\ref{figure1}(a) and \ref{figure1}(b)]. First, in the absence of noise, EME can reduce the statistical error of estimation under the same measurement-shot budget. We present a theoretically verifiable model with $\theta = \braket{A}^2$ and $\theta = \braket{A^2}$, where the statistical error in EME is reduced by at least $50\%$ and $12\%$ with respect to optimal DME. Toward practical applications, we demonstrate the effect of reduced shot noise in EME by analyzing the magnetization fluctuations $\braket{S_z^2}$ (probed experimentally in direct quantum computation, e.g., in Ref.~\cite{Haghshenas2026DigitalQuantumMagnetism}) in the spin-liquid phase of the Kitaev honeycomb model~\cite{KITAEV20062}. 

\begin{figure}
\includegraphics[width=1.0\columnwidth]{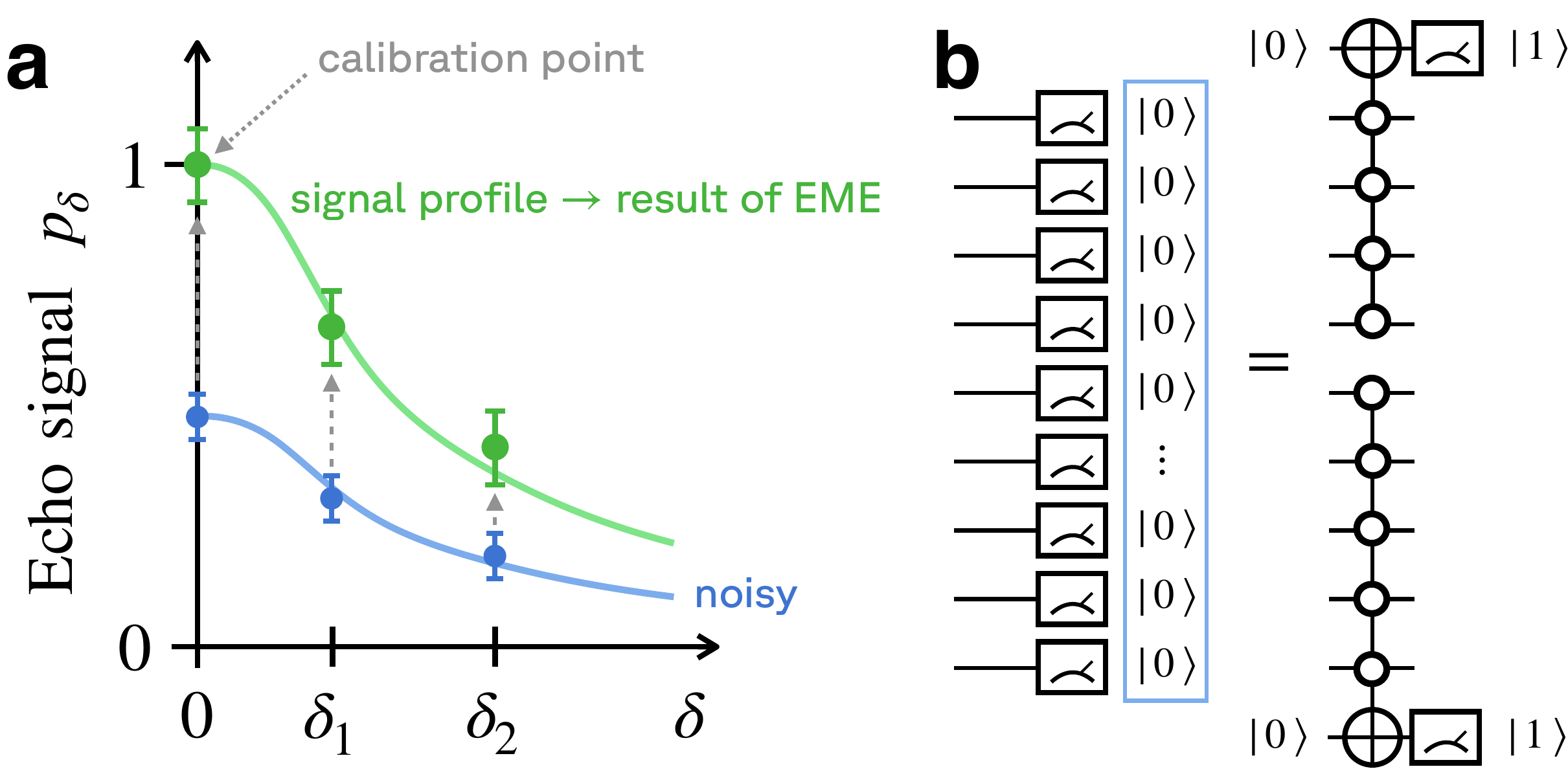}
\caption{\label{figure2} \textbf{Noise mitigation in EME.} (a)~Rectification of the echo signal in the presence of errors via rescaling at the calibration point $p_{\delta = 0} = 1$ in order to remove the noise-induced bias. (b)~Flexibility in trading readout infidelity for gate infidelity.}
\end{figure}

Second, in the regime of small yet non-negligible residual logical errors (pertinent, e.g., to fault-tolerant quantum computers~\cite{Iverson2020Coherence,Kam2025Detrimental}), EME enables one to effectively remove the estimation bias via rescaling the noise-affected echo signal so that it equals unity at $\delta = 0$, since the Loschmidt-echo circuit reduces to a mirror circuit at this calibration point [Fig.~\ref{figure2}(a)]. Importantly, this rectification is noise-agnostic: it requires neither a learned noise model nor controlled noise amplification, on which state-of-the-art error-mitigation methods rely~\cite{filippov2024scalabilityquantumerrormitigation}. Learning and inverting the noise may face significant practical challenges on early fault-tolerant devices. Residual logical errors are rare, correlated, non-Markovian, and decoder-dependent, which makes learning them costly in measurement shots. EME avoids these challenges, as the information needed to remove the bias is extracted from the same echo circuit run at $\delta = 0$ rather than from a separate noise-learning protocol.

Although the bias-free estimation in EME is attained at the cost of increased statistical errors, we show that the noise-induced bias in DME can be much greater and leads to incorrect conclusions about the properties of the target state $U\ket{\boldsymbol{0}}$, for instance, its total spin $S$. In contrast, even in the presence of (residual logical) noise, we show that EME successfully resolves the spin discrimination problem. This is of vital importance as knowledge of the ``right" spin of a molecule or complex can tip the scales to the correct prediction of reaction paths in ubiquitous chemical processes like, for example,  drug metabolism~\cite{Shaik2007,Postils2018,Goings2022}, biological nitrogen fixation~\cite{Sharma2014,Reiher2017,Li2019}, and even oxygen evolution in photosynthesis~\cite{Pantazis2009,Krewald2016,Paul2017,Maskara2025}.

Practical limitations on the EME performance are imposed by how effectively the perturbation $e^{-i \delta A}$ is implementable on hardware for a given operator $A$ and how much the echo signal remains discernible in the noisy scenario. The former factor favours operators whose exponential is cheap, such as $1$-local operators $A = \sum_i A_i$, Pauli strings, and sums of commuting or mutually anticommuting Pauli strings; whereas the latter requires reasonably low gate errors. Since EME targets the return probability to the state $\ket{\boldsymbol{0}} = \ket{0}^{\otimes N}$, the readout errors (growing exponentially in the number of qubits) can be reduced by exploiting few ancilla qubits and (phase-insensitive) multicontrol X-gates, which are known to be efficiently implementable on quantum hardware, with the number of two-qubit gates scaling at most linearly in the number of qubits~\cite{zindorf-2025}, see Fig.~\ref{figure2}(b). Under these circumstances, EME serves as a perfect tool for studying spin systems on hardware with reduced gate errors, e.g., on partly error-corrected quantum computers, where noise-characterization–based error mitigation may face significant practical challenges.

\section{\label{section-stat} Reduction of statistical errors}

The Loschmidt-echo return probability $p_{\delta} = \left| \braket{V_{\delta}}\right|^2$ in circuit $U^{\dag} V_\delta U$ with $V_{\delta} = e^{-i \delta A}$ is expressed through average values in state $U\ket{\boldsymbol{0}}$ as
\begin{eqnarray} 
    p_{\delta} \!\! &=& \!\! 1 - \delta^2 \left( \braket{A^2} \! - \! \braket{A}^2 \right) \nonumber\\ && + \frac{\delta^4}{12} \left( \braket{A^4} \! - \! 4 \braket{A}\braket{A^3} \! + \!  3 \braket{A^2}^2\right) + O(\delta^6). \quad \label{p_delta}
\end{eqnarray}
The linear dependence of signal on $\delta^2$ for $\delta \ll 1$ allows one to extract information about the variance of $A$ and remove a systematic bias due to noise. The same line of reasoning applies to higher-order derivatives $\partial_{\delta}^n  p_\delta |_{\delta = 0}$. However, the advantage of EME in reducing the shot noise in the target quantity emerges at larger values of $\delta$. In what follows, we consider analytically tractable cases where a provable advantage of EME with respect to direct quantum computation is attainable.

\subsection{Dichotomic observables} \label{section-dichotomic-observables}
Should $A$ satisfy $A^2 = I$ (e.g., a Pauli or Majorana operator), then $p_{\delta} = \cos^2\delta + \braket{A}^2 \sin^2\delta$ for any magnitude of $\delta$, which gives access to the quantity $\theta = \braket{A}^2$. The standard estimation error in $M$ circuit executions is defined by the Bernoulli process with $M$ trials, $\Delta(p_{\delta}) = \sqrt{p_{\delta} (1-p_{\delta})/M}$, which translates into 
\begin{equation} \label{dichotomic-echo}
\Delta_{\rm echo}(\braket{A}^2) = \frac{\sqrt{\big(\cos^2\delta + \braket{A}^2 \sin^2\delta \big) \big(1-\braket{A}^2 \big)}}{|\sin\delta| \, \sqrt{M}}.
\end{equation}

Since $A = \Pi_+ - \Pi_- = 2 \Pi_+ - I$, where $\Pi_{\pm}$ is the projector onto the $\pm1$ eigenspace of $A$, we have $\braket{A}^2 = (2p_+ - 1)^2$, where the measurable probability $p_+ = \braket{\Pi_+}$ has the standard error $\Delta(p_+) = \sqrt{p_+(1-p_+)/M}$ in an experiment with $M$ measurement shots. DME of $\braket{A}^2$ incurs a standard error 
\begin{equation} \label{dichotomic-direct}
\Delta_{\rm dir}(\braket{A}^2) \geq 4|2p_+ - 1| \Delta(p_+) = \frac{2|\braket{A}| \sqrt{1-\braket{A}^2}}{\sqrt{M}},
\end{equation}
where the inequality takes into account the situation $\Delta_{\rm dir}(\braket{A}^2) = 4\Delta^2(p_+) > 0$ if $p_+ = 1/2$ ($\braket{A} = 0$). 

Comparing Eqs.~\eqref{dichotomic-echo} and \eqref{dichotomic-direct}, we see that EME has finer resolution whenever $\tan^2\delta > (3\braket{A}^2)^{-1}$. At the optimal value $\delta = \pi/2$, we have $\Delta_{\rm dir} / \Delta_{\rm echo} \geq 2$, i.e., EME at least \emph{halves} the statistical error in estimation of $\braket{A}^2$. Remarkably, the ratio $\Delta_{\rm dir} / \Delta_{\rm echo}$ diverges for $\braket{A} \rightarrow 0$, since the estimation of $p_\delta \rightarrow 0$ has vanishing fluctuations whereas the estimation of $p_+ \rightarrow 1/2$ has the largest fluctuations. This analysis implies that EME is able to reduce the measurement cost by $4$ times ($M_{\rm echo} \leq M_{\rm dir}/4$) to achieve the same accuracy as DME. EME's $75\%$ ``shot savings" for dichotomic observables persist even at the level of Cramer-Rao bounds, i.e., for optimal unbiased estimators built from the two binary distributions: $(p_\delta,1-p_\delta)$ in EME and $(p_+,p_-)$ in DME (see Appendix).

\subsection{Gaussian and peaked observables} \label{section-Gaussian-peaked}

Let the distribution of $A$ in the target state $U\ket{\boldsymbol{0}}$ be Gaussian. This scenario is immediately applicable to continuous-variable states and operations~\cite{Holevo2011}. For instance, if $A$ is any linear combination of position $x$ and momentum $p$ (sharp homodyne observable), then $V_\delta$ reduces to a displacement operator $D(\alpha)$ routinely implemented in quantum optics~\cite{Weedbrook2012}. However, the scenario often holds true for collective spin systems too~\cite{kitagawa1993,ma2011}. 

Assume the distribution of $A$ in the target state is a centered Gaussian ($\braket{A} = 0$). Then all odd moments vanish, $\braket{A^{2m+1}}=0$, and all even moments are expressed through the second moment, $\braket{A^{2m}}= (2m-1)!!\braket{A^2}^m$. This implies that DME of $\theta = \braket{A^2}$ with $M$ circuit executions (measurement shots) results in the standard error 
\begin{equation} \label{ste-dir}
    \Delta_{\rm dir}(\braket{A^2}) = \sqrt{\frac{\braket{A^4}- \braket{A^2}^2}{M}} = \frac{\sqrt{2} \braket{A^2}}{\sqrt{M}}.
\end{equation}

\begin{figure}
\includegraphics[width=1.0\columnwidth]{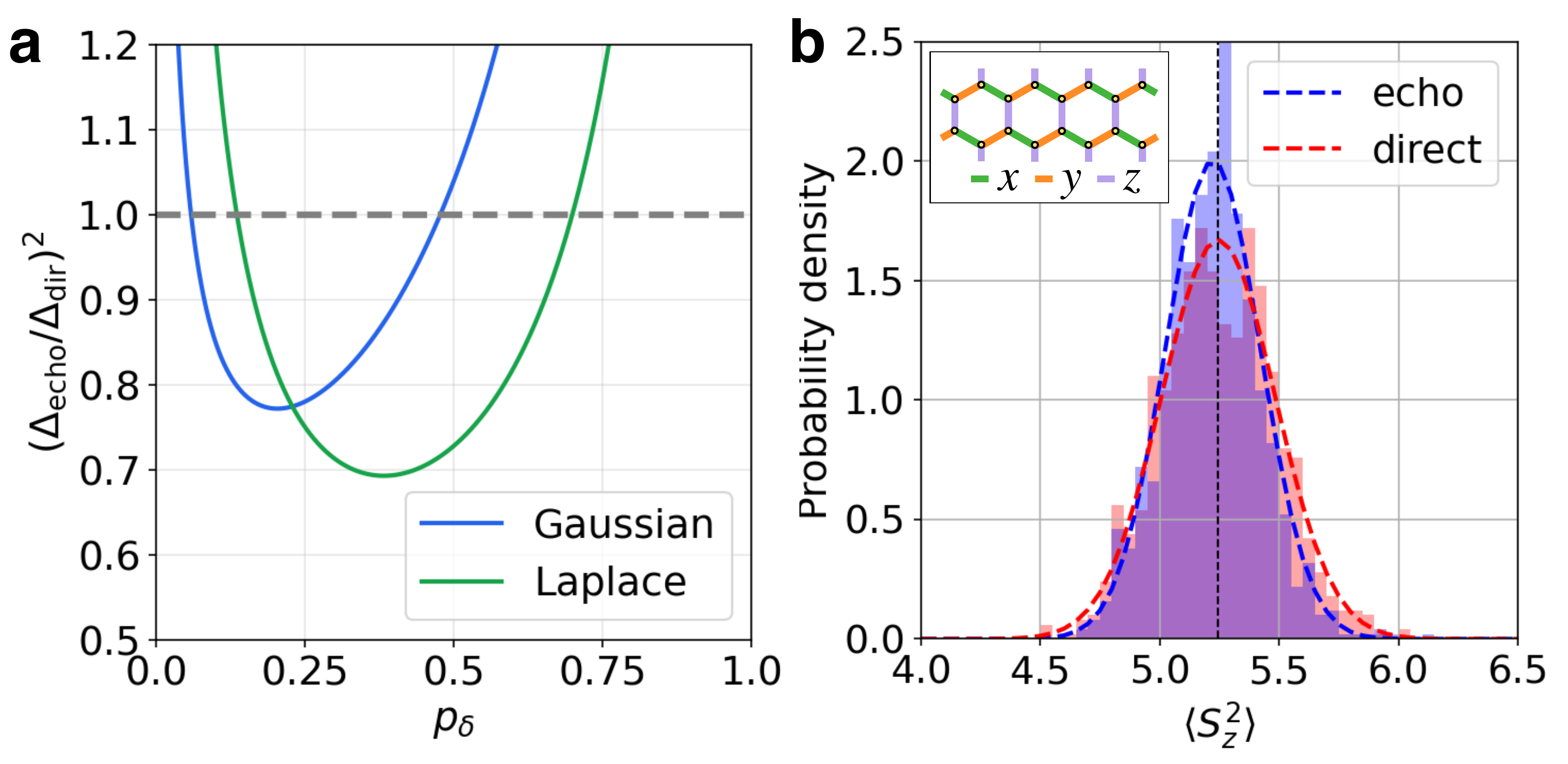}
\caption{\label{figure3} \textbf{Reduction of statistical errors in EME.} (a)~Shots saving factor $(\Delta_{\rm echo} / \Delta_{\rm dir})^2$ in estimating variance of Gaussian- and Laplace-distributed observables. (b)~Histogram of estimations of magnetization fluctuations $\braket{S_z^2}$ in the spin-liquid-phase ground state of the $16$-qubit Kitaev honeycomb model with $J_x = 0.462$, $J_y  = 0.378$, $J_z  = 0.160$ (inset panel) based on $M=1{,}000$ measurement shots and $\delta = 0.54$, with the vertical dotted line representing the exact value $\braket{S_z^2}$.}
\end{figure}

The echo probability~\eqref{p_delta} is exactly expressed through the second moment $\braket{A^2}$ for any $\delta$ as the (modulus-squared) Fourier transform of a normal density,
\begin{equation} \label{exponential-profile}
    p_{\delta} = \left| \braket{e^{-i \delta A}} \right|^2 = e^{-\delta^2 \braket{A^2}},
\end{equation}
thus enabling the estimation of the unknown distribution width, $\braket{A^2} = - \ln p_{\delta} / \delta^2$. The standard estimation error of the echo probability in $M$ circuit executions is defined by the Bernoulli process with $M$ trials, $\Delta(p_{\delta}) = \sqrt{p_{\delta} (1-p_{\delta})/M}$. Propagating this error, we obtain
\begin{equation} \label{ste-eme}
    \Delta_{\rm echo}(\braket{A^2}) = \frac{f_{\rm G}(p_{\delta}) \braket{A^2}}{\sqrt{M}}, \qquad  f_{\rm G}(p_{\delta}) = \frac{\sqrt{1-p_{\delta}}}{\sqrt{p_{\delta}}(-\ln p_{\delta})} .
\end{equation}
The function $f_{\rm G}$ attains its minimum $f_{\rm G}^{\ast} \approx 1.24 < \sqrt{2}$ at $p_\delta^{\ast} \approx 0.2$, manifesting the reduction of statistical error in EME by $12\%$ with respect to the standard quantum limit in DME, Eq.~\eqref{ste-dir}. In other words, EME saves up to $23\%$ of measurement shots while achieving the same estimation accuracy as DME [see Fig.~\ref{figure3}(a)].

In practice, EME circuits should be run with the parameter $(\delta^{\ast})^2 = -\ln p_{\delta}^{\ast}/ E(A^2) \approx 1.6 / E(A^2)$, where $E(A^2)$ is an \emph{a priori} estimate of the target quantity $\braket{A^2}$. Since $f_{\rm G}(p_{\delta}) < \sqrt{2}$ in a wide range of $p_{\delta}$, EME  keeps smaller statistical errors than DME even if $E(A^2)$ deviates from $\braket{A^2}$ by $-44\%$ to $+116\%$.

The reduced statistical error in EME takes place also for non-Gaussian states. Consider a Laplace distribution $|\psi(x)|^2$ originating from a ground state of the Dirac delta potential well, $\psi(x) = \sqrt{\kappa} e^{-\kappa |x|}$. Let $A=x$, then $V_{\delta} = e^{-i x\delta}$ is a momentum translation operator, such that the return probability in Loschmidt echo can be interpreted as the overlap between two shifted wavefunctions in the basis of the canonically conjugated observable (momentum). A desired state property (for instance, $\theta = \braket{A^2}$) is extracted in the most efficient way by properly choosing the shift $\delta$, whose magnitude affects the echo probability $p_{\delta} = 16\kappa^4/(4\kappa^2 + \delta^2)^2$. The error in estimating $\braket{A^2} = 1/(2\kappa^2)$ from this echo profile with $M$ measurement shots in EME equals $\Delta_{\rm echo}(\braket{A^2}) = f_{\rm L}(p_{\delta}) \braket{A^2} / \sqrt{M}$, where $f_{\rm L}(p_{\delta}) = (1+\sqrt{p_{\delta}}) / 2 \sqrt{p_{\delta}(1 - p_{\delta})}$. DME of the position variance with $M$ measurement shots has the standard error $\Delta_{\rm dir}(\braket{A^2}) = \sqrt{5} \braket{A^2} / \sqrt{M}$, which is approximately $1.34$ times higher than the lowest value $\Delta_{\rm echo}(\braket{A^2})$ in EME attainable at $p_{\delta}^{\ast} \approx 0.38$ (when $1-p_{\delta}^{\ast}$ equals the reciprocal of the golden ratio). However, a preciser estimation in DME is attainable via the relation $\braket{A^2} = 2\braket{|A|}^2$ that takes place for the Laplace distributions. This results in $\Delta_{\rm dir}^{\rm opt}(\braket{A^2}) = 2 \braket{A^2} / \sqrt{M}$ that saturates the Cramer-Rao bound and sets the standard quantum limit (see Appendix). Therefore, even with respect to optimal DME, EME saves up to $31\%$ shots in estimating $\braket{A^2}$ with the same accuracy [see Fig.~\ref{figure3}(a)]. 

The developed theory extends well beyond continuous variables. For example, if the generator $A$ is a discrete observable with an equidistant spectrum such as the angular momentum, then the perturbation $V_{\delta}$ plays the role of the discrete Fourier transform in the eigenbasis of $A$, essentially resulting in the same observations as in the continuous-variable scenario. For example, the magnetization operator $A=S_z$ for $N$ spin-$\frac{1}{2}$ particles has the spectrum $\lambda_k \in \frac{1}{2} \times \{-N, -N + 2, \ldots, N\}.$ EME can efficiently estimate the squared magnetization $\braket{S_z^2}$ for states where Eqs.~\eqref{exponential-profile} and \eqref{ste-eme} hold true approximately.

\begin{example} \label{example-1}
Consider a unitary quantum circuit that prepares the ground state $U\ket{\boldsymbol{0}}$ of a Kitaev honeycomb model~\cite{KITAEV20062} with Hamiltonian $H = -J_x \sum_{x\text{-links}} \sigma_j^x \sigma_k^x - J_y \sum_{y\text{-links}} \sigma_j^y \sigma_k^y - J_z \sum_{z\text{-links}} \sigma_j^z \sigma_k^z$ for $N$ qubits on a periodic lattice. Let $A$ be the magnetization $S_z=\frac{1}{2}\sum_i \sigma_i^z$, which is zero-centered in the ground state if $J_x,J_y,J_z \neq 0$ ($\braket{S^z} = 0$). The variance $\braket{S_z^2}$ is of interest as its deviation from $N/4$ quantifies the degree of $z$-correlations in the spin liquid. 

The average value $\braket{S_z^2}$ can be estimated either directly via measurements of the state $U\ket{\boldsymbol{0}}$ in the computational basis, or indirectly in EME with perturbation $V_{\delta} = \exp(-i\delta S_z) = \bigotimes_{i=1}^N R_Z(\delta),$ composed of readily-implementable single-qubit gates on every qubit. Figure~\ref{figure3}(b) depicts the measurement-outcome histograms obtained in numerical simulations for both scenarios, indicating that EME has lower statistical error in determining $\braket{S_z^2}$ for the considered spin-liquid phase.
\end{example}

\section{\label{section-noise-removal} Removal of the noise-induced estimation bias}

Current quantum computers are inherently noisy; however, they will remain so even if equipped with the error correcting codes that significantly reduce but do not eliminate the errors completely (see, e.g., some recent experimental advances in the field~\cite{GoogleQuantumAI2023,Bluvstein2024,Brock2025,GoogleQuantumAI2025,Paetznick2026} and reviews~\cite{Iverson2020Coherence,Kam2025Detrimental,Devitt2013,Terhal2015,Campbell2017,Roffe2019} on residual logical errors in fault tolerant quantum computers). Therefore, the accumulation of surviving errors in large-volume quantum circuits will inevitably affect the precision of observable estimations in the era of fault-tolerant computing too, introducing a systematic bias in DME in Fig.~\ref{figure1}(a) regardless of the number of circuit executions (measurement shots). As we show in Example~\ref{example-2} below, the noise-induced systematic bias leads to incorrect conclusions about the state properties. 

In contrast to DME, the EME circuit is equipped with a natural calibration point: when $\delta=0,$ one has a mirror circuit that yields $p_{0} = 1$ in the noiseless scenario. In actual noisy quantum circuits this probability is reduced down to $\widetilde{p}_0 < 1$. Assuming $\delta$-uniform signal deterioration due to noise, the rectified echo signal $\widetilde{p}_{\delta} / \widetilde{p}_0$ serves as an effective estimate for the noiseless value $p_{\delta}$. However, the total number of $M = M_{0} + M_{\delta}$ shots should be split between two noisy circuits (without and with $V_{\delta}$) in order to estimate $p_{\delta}$. (Should the signal profile be reconstructed through multiple $\delta$-points, the total measurement shot budget is to be divided accordingly.) Assuming the exponential profile~\eqref{exponential-profile} and following the lines of Ref.~\cite[Appendix B]{filippov2024scalabilityquantumerrormitigation}, we conclude that the statistical error in estimating the slope attains minimum at $(M_{0}^{\ast} / M_{\delta}^{\ast})^2 = {\frac{1-\widetilde{p}_0}{\widetilde{p}_0}} / {\frac{1-\widetilde{p}_{\delta}}{\widetilde{p}_{\delta}}}$ and equals 
\begin{equation} \label{ste-eme-noisy}
    \Delta_{\rm echo}^{\ast}(\braket{A^2}) = \frac{1}{\delta^2 \sqrt{M}} \left( \sqrt{\frac{1-\widetilde{p}_0}{\widetilde{p}_0}} + \sqrt{\frac{1-\widetilde{p}_{\delta}}{\widetilde{p}_{\delta}}} \right).
\end{equation}
If $\braket{A^2} \neq 0$, then Eq.~\eqref{ste-eme-noisy} allows additional minimization with respect to $\delta^2 = \ln(\widetilde{p}_0 / \widetilde{p}_{\delta}) / \braket{A^2}$. This yields $\Delta_{\rm echo}^{\ast}(\braket{A^2}) / \braket{A^2} = 1 / (2\sqrt{\widetilde{p}_{\delta}^{\ast}(1-\widetilde{p}_{\delta}^{\ast})M})$, where $\widetilde{p}_{\delta}^{\ast}$ is a solution of  $\ln( \widetilde{p}_0 / \widetilde{p}_{\delta}^{\ast} ) / (2\sqrt{\widetilde{p}_{\delta}^{\ast}(1-\widetilde{p}_{\delta}^{\ast})}) = \sqrt{\frac{1-\widetilde{p}_{0}}{\widetilde{p}_{0}}} + \sqrt{\frac{1-\widetilde{p}_{\delta}^{\ast}}{\widetilde{p}_{\delta}^{\ast}}}$. 

In the absence of noise ($\widetilde{p}_{0} = 1$), Eq.~\eqref{ste-eme-noisy} reduces to Eq.~\eqref{ste-eme} and implies lower statistical errors in EME than in DME. Analysis of the optimal solution shows that the EME advantage in reduced statistical error holds true ($\Delta_{\rm echo}^{\ast}(\braket{A^2}) / \braket{A^2} < \sqrt{2/M}$) also in the noisy scenario if the return probability in the mirror circuit $\widetilde{p}_{0} \geq 0.95$. In noisier circuits ($\widetilde{p}_{0} < 0.95$) the statistical errors in EME can be noticeably larger than in DME. In this case, the advantage of EME is in the removal of the noise-induced systematic bias, and the increased statistical error is an inherent cost of all error-mitigation methods~\cite{Tsubouchi2023,filippov2024scalabilityquantumerrormitigation}.

\begin{figure}
\includegraphics[width=1.0\columnwidth]{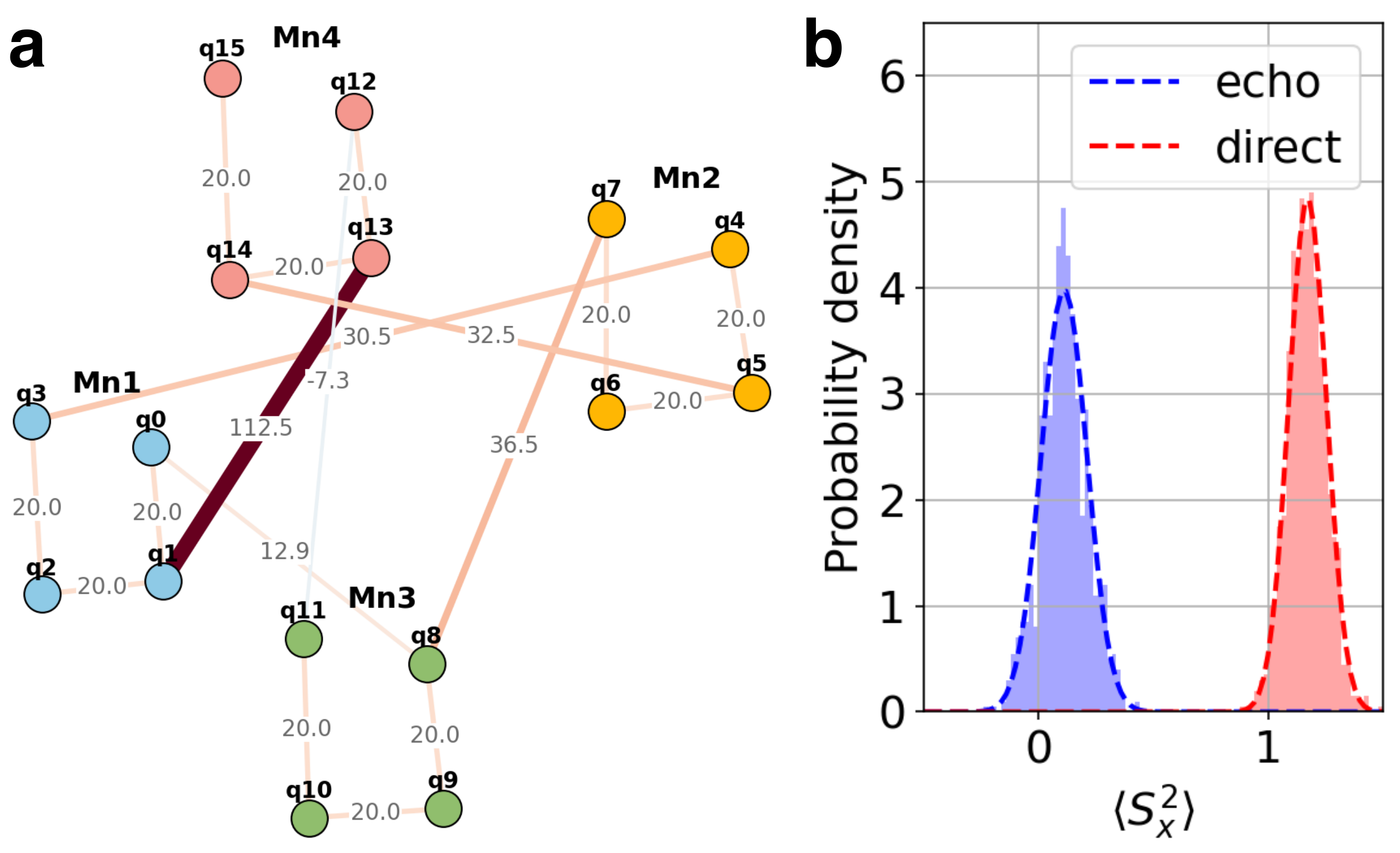}
\caption{\label{figure4} \textbf{Removal of the noise-induced bias in the spin discrimination problem.} (a)~Graph of spin interactions $J_{ab}$ [cm$^{-1}$] in the Hamiltonian $H = \sum_{a,b} J_{ab} \vec{\sigma}_a \cdot \vec{\sigma}_b$, whose ground state with $M_z = 0$ is examined with respect to being the singlet ($S=0$) or the triplet ($S=1$) via estimation of $\braket{S_x^2}$. (b)~Histogram of noisy estimations $\braket{S_x^2}$ obtained via DME in the $X$ basis with $M=1{,}000$ shots, and through EME with $\delta = 1$, $M_0 = M_{\delta} = 500$. The noise model is the same in both methods and corresponds to $\widetilde{p}_0 \approx 0.3$. Noise leads to the overestimation of $\braket{S_x^2}$. EME largely removes the bias and correctly identifies the actual singlet state, whereas DME misidentifies it with the triplet state.}
\end{figure}

\begin{example} \label{example-2}
Consider the spin Hamiltonian $H = \sum_{a,b} J_{ab} \vec{\sigma}_a \cdot \vec{\sigma}_b$, which has the same structure as that for the ${{\rm Mn}_4 {\rm O}_5 {\rm Ca}}$ core of the oxygen-evolving complex~\cite{Maskara2025} (a catalyst central to photosynthesis~\cite{Paul2017}). Since $[H,S_z] = 0$, consider a unitary quantum circuit that prepares the ground state $U\ket{\boldsymbol{0}}$ of $H$ in the specific zero-magnetization sector ($M_z = 0$)~\cite{bravyi2017tapering}. The goal of measurement is to resolve the spin discrimination problem: what is the total spin $S = 0, 1, \ldots$ in the prepared state? Correctly answering the spin discrimination problem is of high importance not only for the oxygen evolution in photosynthesis~\cite{Pantazis2009,Krewald2016,Paul2017,Maskara2025} but also for identifying whether a particular chemical reaction path is accessible and thermodynamically favorable, such as, for example in metabolization mechanisms~\cite{Shaik2007,Postils2018,Goings2022} and biological nitrogen fixation~\cite{Sharma2014,Reiher2017,Li2019}. 

The measurement of $\braket{S_x^2}$ resolves the discrimination problem because $\braket{S_x^2} = \braket{S_y^2} = \frac{1}{2}S(S+1)$, e.g., $\braket{S_x^2} = 0$ in the singlet state ($S=0$) and $\braket{S_x^2} = 1$ in the triplet state ($S=1$). The magnitude of $\braket{S_x^2}$ is addressed in DME via measuring each qubit in the $X$-basis, whereas EME deals with the qubit-local perturbation $V_{\delta} = \exp(-i\delta S_x) = \bigotimes_{i=1}^N R_X(\delta)$. 

Fig.~\ref{figure4}(a) depicts the particular $16$-spin model whose ground state is being analyzed. Fig.~\ref{figure4}(b) illustrates the result of estimating $\braket{S_x^2}$ with DME and with the EME circuit, both with the same noisy implementation of $U$ and $U^{\dag}$ (gate-local depolarization following each gate in the matrix-product-state ansatz~\cite{schon2005sequential,ran2020encoding}). Noise typically shifts the genuine estimation toward $\frac{N}{4}$, where $N$ is the number of spins, because $S_x^2 = \frac{N}{4} I + \frac{1}{4} \sum_{i \neq j} \sigma_i^x \sigma_j^x$. In our case, $N=16$, and the noise leads to the overestimation of $\braket{S_x^2}$ in DME. For the considered noise intensity, the result of DME suggests that the state is likely in the triplet configuration ($\braket{S_x^2}_{\rm dir} = 1.17 \pm 0.08$), whereas in reality the ground state has the singlet configuration---in full agreement with the EME result $\braket{S_x^2}_{\rm echo} = 0.11 \pm 0.1$. (Remarkably, due to indirectness of the EME estimation, the estimation of a non-negative operator $S_x^2$ in EME can exhibit negative fluctuations.) Despite the fact that the statistical errors are generally greater in EME estimation than in DME, it is EME that correctly solves the spin discrimination problem due to the in-built removal of noise-induced systematic bias.
\end{example}

The degree to which the systematic noise-induced bias can be removed in EME depends on the very nature of noise and the circuit compilation. Should the noise be global depolarizing, the bias is removed completely [up to the relative error $\sim (1-\widetilde{p}_0)(\widetilde{p}_{\delta}^{-1} - \widetilde{p}_0^{-1}) 2^{-N}$ that is exponentially small in the number $N$ of qubits]. The bias due to unital but not global depolarizing noise (as in Example~\ref{example-2}) is expected to be removed to a large extent because of its effective averaging toward white noise in complex circuits~\cite{dalzell2024random}. The effect of coherent noise components is suppressed if each individual circuit execution in EME alternatively exploits the sign-randomized perturbation $V_{\pm\delta}$, Pauli twirling~\cite{geller2013}, and randomized compiling in general~\cite{wallman2016noise}.  

\section{\label{section-discussion} Discussion and conclusions}

In the low-noise regime ($\widetilde{p}_0 \geq 0.95$), the proposed EME estimation method is shown to have theoretical guarantees of outperforming DME for specific observables in terms of statistical accuracy, even if the observable is diagonal in the computational basis. For the reasons of higher statistical accuracy, EME better suits the implementation on fault-tolerant quantum computers with reduced error rates. 

EME can also be successfully run on currently available and early fault-tolerant quantum computers with the aim to remove the noise-induced bias in estimation. EME exhibits multiple advantages in noise removal. 

First, it is \emph{noise-agnostic} and does not require precise noise characterization, which would require additional resources that are not generally affordable in the regime of low measurement repetition rate (measurement-shot scarcity), especially taking into account the correlated and non-Markovian nature of residual noise in the fault-tolerant regime~\cite{Iverson2020Coherence,Kam2025Detrimental}. The remarkable fact about the removal of noise-induced bias in EME is that the echo circuit in Fig.~\ref{figure1}(b) is twice deeper and effectively accumulates twice the noise in comparison with the direct-estimation circuit in Fig.~\ref{figure1}(a). Nevertheless, EME provides a correct solution to the spin discrimination problem in the presence of noise in contrast to the direct-estimation strategy (Example~\ref{example-2}). 

Second, EME implementation is \emph{adaptable} in practice:
\begin{itemize}[leftmargin=*, labelindent=1em, itemsep=2pt, parsep=2pt, topsep=2pt, partopsep=0pt, labelsep=0.5em, align=left]
\item Coherent noise components can be suppressed by exploiting the sign-randomized perturbation $V_{\pm\delta}$, Pauli twirling~\cite{geller2013}, and randomized compiling~\cite{wallman2016noise}.
\item The optimal choice for the proportion of shots $M_0/M_{\delta}$ can be made on the fly during the stage of collecting measurement outcomes in the zero-perturbation setup (estimation of $\widetilde{p}_0$). 
\item If read-out errors are prohibitively high, the number of final measurements could be traded for gates [Fig.~\ref{figure2}(b)], so that only a few ancilla qubits are actually measured. 
\item The read-out signal can be also improved by exploiting majority voting in read-out error correction~\cite{czaban2026repetitioncodebasedreadouterrordetection} and using subsystem Loschmidt echoes~\cite{karch2025}.
\item To homogenize the noise in circuits with $\delta = 0$ and $\delta \neq 0$, the identity map $V_{\delta=0}$ can inherit the form of $V_{\delta \neq 0}$ in terms of the control pulses [e.g., $V_{\delta=0} = \bigotimes_{i=1}^N R_Z(2\pi)$].
\item The choice of the $\delta$-parameter is adaptable to the \emph{a priori} estimation of the observable and the allowed limitations on contamination of the exponential profile, Eq.~\eqref{exponential-profile}, by higher-order terms from Eq.~\eqref{p_delta}. 
\item For general wavefunctions, EME enables estimating several functions $\theta (\braket{A},\braket{A^2},\ldots)$ from the signal profile in Eq.~\eqref{p_delta}.
\end{itemize}

Third, while a general EME perturbation $e^{-i \delta A}$ may be limited in its implementation on hardware, there is a variety of \emph{practical} applications addressable with qubit-extensive operators $A = \sum_i A_i$ that perfectly suit the implementation in the EME setup due to the reduction of $e^{-i \delta A}$ to a layer of single-qubit gates. These applications include, e.g., the study of magnetization fluctuations in quantum materials (Example~\ref{example-1}) and the spin discrimination problem (Example~\ref{example-2}), where $A=\frac{1}{2} \sum_i \sigma_i^{\alpha}$ is the total spin projection $S_{\alpha}$. Beyond 1-local operators, $e^{-i \delta P}$ for a $k$-local Pauli string $P$ requires only $O(k)$ CNOT gates and depth $O(k)$. Moreover, at the optimal angle $\delta = \pi/2$ for dichotomic observables (Sec.~\ref{section-dichotomic-observables}), it reduces to $-iP$, i.e., a layer of single-qubit Pauli gates, regardless of $k$. If $A$ is a sum of mutually commuting Pauli strings, e.g., Ising-type operators $\sum_{i,j} J_{ij} Z_i Z_j$, then $e^{-i \delta A}$ is implemented exactly as a product of such exponentials. If $A$ is a sum of non-commuting terms, then $e^{-i\delta A}$ would in general require an approximate implementation; nevertheless, it remains exactly implementable at low cost in several relevant cases, e.g., for sums of mutually anticommuting Pauli strings, which can be rotated into a single Pauli string~\cite{izmaylov2020unitary,ralli2021implementation}, and for quadratic fermionic operators, whose exponentials are fermionic Gaussian unitaries realized by linear-depth circuits of Givens rotations~\cite{kivlichan2018quantum,jiang2018quantum}, while for local operators product formulas converge rapidly owing to the commutator scaling of the Trotter error~\cite{childs2021theory}.

EME opens a promising avenue in quantum computing, where the estimations are made indirectly via perturbing the prepared quantum state and exploiting interference in order to highlight the response to perturbation. EME leverages a fundamental difference between unitary operations and measurements and provides a superior resolution as compared to DME, while enabling a significant suppression of the effect of noise on observable estimation due to existence of the natural calibration point.

\smallskip

\paragraph*{Competing interests}
Elements of this work are included in patent applications filed by Algorithmiq currently pending with the European Patent Office.

\paragraph*{Use of AI tools}
The authors used Claude Opus 5.5 to edit the language of the paper, to identify the couplings $J_x$, $J_y$, $J_z$ and $J_{ab}$ used in Examples~\ref{example-1} and \ref{example-2}, and to check algebra in Appendix. All other aspects of this work, including the conception of the method, theoretical derivations, numerical simulations, data analysis, and figures, were carried out by the authors without the use of AI tools. All AI-outputs were verified by the authors, who take full responsibility for the content of this paper.

\paragraph*{Author contributions}
SNF conceived the method, EME for Gaussian-distributed observables, and examples. 
TT developed the Fisher-information analysis and EME for observable distributions from the scale family.
SNF and TT derived the results for dichotomic observables.
SK guided the chemistry aspects and the spin-discrimination problem, pointing to the oxygen-evolving-complex model.
GGP proposed examining EME in the absence of noise, a direction in which SNF established its statistical advantage.
SNF produced the figures.
All authors participated in scientific discussions to set the general direction of the work, discussed the results, and contributed to writing the manuscript.

\bibliography{bibliography}

\appendix*
\section{Estimation theory}
Here we review the results obtained in the noiseless scenario from the viewpoint of the Cramer-Rao bound and the Fisher information~\cite{cover2006elements}. We deal with two types of distributions: (i) a distribution $P_{\rm dir}(x|\theta)$ of outcomes $x$ in DME (eigenvalues of the operator $A$), which allows to extract information about the desired property $\theta=\theta (\braket{A}, \braket{A^2}, \ldots)$; (ii) a binary distribution $P_{\rm echo}(x|\theta,\delta) \equiv (p_\delta, 1-p_\delta)$ in EME, where the event $x$ is either observation of $0 \ldots 0$ or observation of any other bitstring (from $\Omega \backslash \{0 \ldots 0\}$) as an echo outcome. Note that $\delta$ is a fixed known parameter (in contrast to the metrological problems of identifying $\delta$) and the target quantity under estimation is the particular value $\theta=\theta (\braket{A}, \braket{A^2}, \ldots)$ that implicitly parametrizes the distributions. 

The optimal unbiased estimator $\hat\theta_P$ satisfies conditions
\begin{equation}
\mathbb E[\hat\theta_P ] =\theta, \quad {\rm Var}[\hat\theta_{P}] =\frac{1}{I_{P}(\theta) M}, \label{estimator_variance}
\end{equation}
where $M$ is the number of measurement shots and $I_P(\theta)$ is the Fisher information. The latter is given by the following expressions for discrete and continuous outcomes, respectively:
\begin{equation}
    I_P(\theta) = \sum_{j} \frac{(\partial_\theta P_{x_j}(\theta))^2}{P_{x_j}(\theta)}, \qquad
    I_P(\theta) = \int \frac{(\partial_\theta P_x(\theta))^2}{P_x(\theta)} \, dx.
\end{equation}

In the case of the dichotomic observable $A$ and $\theta = \braket{A}^2$ (Sec.~\ref{section-dichotomic-observables}), we have $P_{\rm dir}(\pm 1|\theta) = \frac{1}{2}(1 \pm \sqrt{\theta})$ and $P_{\rm echo} = (p_\delta, 1-p_\delta)$, where $p_\delta=\cos^2\delta+\theta \sin^2\delta$. Straightforward calculations yield 
\begin{equation}
    \max_{\delta} I_{\rm echo}=\frac{1}{\theta(1-\theta)}=4I_{\rm dir},
\end{equation}
where the maximum is attained at the angle $\delta=\pi/2$. The obtained relation for the Fisher information manifests the advantage of EME at the fundamental level of optimal unbiased estimators. 

Consider an operator $A= \int x \ket{x} \bra{x} dx$ with uniform continuous spectrum (such as the one-dimensional position or momentum). We shall assume that the associated probability density $P_{\rm dir}(x|\theta)=\left|\braket{x|\psi}\right|^2$ has the form of a \emph{scale family}, namely,
\begin{equation}
    P_{\rm dir}(x|\theta) = \alpha_\theta \; q \left(\alpha_\theta x \right),
\end{equation}
where $q(u)$ is a fixed probability density. The function $q(u)$ defines shape of the probability density, while $\alpha_\theta > 0$ sets the scale. Explicit calculation yields
\begin{equation} \label{I-dir-scale}
    I_{\rm dir} = \left( \partial_\theta \ln \alpha_\theta \right)^2 \int \frac{\left[q(u)+uq'(u)\right]^2}{q(u)} du.
\end{equation}

The echo probability reads
\begin{equation}
    p_\delta(\theta) = \left|\int P_{\rm dir}(x | \theta) e^{-i\delta x} dx \right|^2 = \left|\tilde q\left(\delta/ \alpha_{\theta} \right)\right|^2,
\end{equation}
where $\tilde q(v)=\int q(u)e^{-iuv} du$ is the characteristic function of the probability density $q(u)$. The Fisher information for the distribution $(p_\delta,1-p_{\delta})$ is
\begin{equation} \label{I-echo-scale}
    I_{\rm echo} = \left( \partial_\theta \ln \alpha_\theta \right)^2\frac{4v^2\big(\partial_v\left|\tilde q(v)\right|\big)^2}{1-\left|\tilde q(v)\right|^2}, \quad v=\delta/ \alpha_{\theta}.
\end{equation}
This can be further maximized over $v=\delta/\alpha_{\theta}$ to provide the optimal Fisher information achievable in the echo setup. Note that the optimal $v$ (hence the optimal $\delta$) depends implicitly on the unknown parameter $\theta$. In practice, adaptive procedures may be used to approach this limit (e.g., starting from a rough estimate of $\theta$, and adaptively improving both the estimate and the corresponding choice of $v$). Comparison of Eqs.~\eqref{I-dir-scale} and \eqref{I-echo-scale} shows that the advantage factor
\begin{equation}
    \max_v I_{\rm echo} / I_{\rm dir} \equiv F[q]
\end{equation}
is a functional of a unitless probability density $q$ only. 

Given a probability distribution $q$, EME can potentially save $S \equiv 1-F[q]^{-1}$ measurement shots while providing the same accuracy as DME. If $q(u) \propto e^{-u^2}$, then $F[q] \approx 1.295$ and $S \approx 23\%$. If $q(u) \propto e^{-|u|}$, then $F[q] \approx 1.443$ and $S \approx 31\%$. These values coincide with the optimal results for Gaussian- and Laplace-distributed observables in Sec.~\ref{section-Gaussian-peaked}, meaning the reported statistical errors are smallest possible. 

\end{document}